\documentclass[12pt]{article}
\usepackage[utf8]{inputenc}
\usepackage[margin=2cm]{geometry}
\usepackage{graphicx}
\usepackage{xcolor}
\usepackage{amsmath}
\usepackage{amssymb}
\usepackage{bm}
\usepackage{placeins}
\usepackage{setspace}
\usepackage[super,sort&compress]{natbib}
\usepackage[mathlines]{lineno}
\usepackage{hyperref}
\usepackage{xurl}
\setcitestyle{super,comma}
\makeatletter
\AtBeginDocument{\def\@cite#1#2{\textsuperscript{[{#1\if@tempswa , #2\fi}]}}}
\makeatother

\hypersetup{colorlinks=true, linkcolor=black, citecolor=black, urlcolor=blue}
\makeatletter
\renewcommand\section{\@startsection{section}{1}{0pt}{2ex plus .5ex minus .2ex}{1ex}{\normalfont\large\bfseries}}
\renewcommand\subsection{\@startsection{subsection}{2}{0pt}{1.5ex plus .5ex minus .2ex}{0.5ex}{\normalfont\normalsize\bfseries}}
\makeatother

\newcommand*\patchAmsMathEnvironmentForLineno[1]{%
  \expandafter\let\csname old#1\expandafter\endcsname\csname #1\endcsname
  \expandafter\let\csname oldend#1\expandafter\endcsname\csname end#1\endcsname
  \renewenvironment{#1}{\linenomath\csname old#1\endcsname}{\csname oldend#1\endcsname\endlinenomath}}
\newcommand*\patchBoth[1]{\patchAmsMathEnvironmentForLineno{#1}\patchAmsMathEnvironmentForLineno{#1*}}
\AtBeginDocument{\patchBoth{equation}\patchBoth{align}}

\begin{document}
\doublespacing

\begin{center}
{\Large\bfseries Nearly All-Angle Optical Absorption in Two-Dimensional Group-III Monochalcogenides}\\
\vspace{1.0em}
{\large
Vo Khuong Dien$^{1,2}$,
Guan-Hao Peng$^{1, \ast \ast}$,
Ching-Hung Shih$^{3}$,
Jhen-Dong Lin$^{1}$,
Ping-yuan Lo$^{1}$,
Wei-Hua Li$^{1}$,
Chao-Hsin Chien$^{3}$,
Shun-Jen Cheng$^{1, 4, 5 \ast}$
}\\
\vspace{0.7em}
{\small
$^{1}$Department of Electrophysics, National Yang Ming Chiao Tung University, 1001 University Road, Hsinchu 300093, Taiwan\\
$^{2}$Department of Physics, College of Natural Sciences, Can Tho University, Campus II, 3/2 Street, Can Tho 900000, Vietnam\\
$^{3}$Institute of Electronics, National Yang Ming Chiao Tung University, 1001 University Road, Hsinchu 300093, Taiwan\\
$^{4}$Center for Theoretical and Computational Physics, National Yang Ming Chiao Tung University, 1001 University Road, Hsinchu 300093, Taiwan\\
$^{5}$Institute of Physics, National Yang Ming Chiao Tung University, 1001 University Road, Hsinchu 300093, Taiwan\\
\vspace{0.3em}
$^{\ast}$e-mail: sjcheng@nycu.edu.tw\\
$^{\ast \ast}$e-mail: bnm852i@gmail.com
}
\end{center}

\section*{Abstract}
While two-dimensional (2D) materials are a promising platform for state-of-the-art optoelectronics, the anisotropy of their optical polarization obstructs the development of angle-insensitive photonic devices such as broad-angle light-harvesting absorbers. In most 2D semiconductors, such as atomically thin transition-metal dichalcogenides (TMDs), the dominant transition dipoles are strictly confined to the in-plane ($x$--$y$) directions, leading to extremely weak absorption of obliquely incident light. Here, by performing first-principles-based computations of the exciton spectra, we reveal that group-III monochalcogenide GaSe acts as an intrinsic, nearly angle-independent absorber, with comparable out-of-plane and in-plane excitonic dipoles. This counterintuitive photonic feature arises from the interplay of band symmetry, spin-orbit coupling, and electron-hole exchange interaction, which effectively repairs the anisotropy of the optical polarization and enables the fine-tuning of angle-dependent absorption by altering the dielectric environment and number of layers. This discovery suggests group-III monochalcogenides as a platform for omnidirectional optoelectronic devices based on van der Waals stacked 2D materials.

\medskip
\noindent\textbf{Keywords:} excitons, two-dimensional semiconductors, group-III monochalcogenides, angle-dependent optical absorption, Bethe--Salpeter equation

\section{Introduction}
The demand for omnidirectional, high-efficiency light harvesting has driven the development of all-angle absorbers, which are essential for maintaining stable operation in environments where the direction of incident energy is variable or unpredictable. For a variety of emerging photonic and optoelectronic technologies, including thermophotovoltaics,\cite{chou2014design} broadband photodetection,\cite{li2014metamaterial} infrared sensing,\cite{liu2010infrared} and wide-angle light-harvesting platforms,\cite{hou2022wide, lin2020structured} strong optical absorption over a broad range of incidence angles is highly desirable. By sustaining high absorptivity at oblique angles, such structures can reduce the efficiency loss typically caused by impedance mismatch at non-normal incidence. This angular robustness is also attractive for energy-harvesting applications, where it can improve photon capture over a broad range of illumination conditions without the need for active mechanical tracking or artificial photonic meta-architectures.\cite{hou2022wide, chou2014design, wu2022ultra, chowdhary2021polarization}

Two-dimensional (2D) materials have emerged as a promising platform for extensive applications in optoelectronics owing to their strong excitonic effects.\cite{jariwala2014emerging, mak2016photonics} In most 2D semiconductors such as atomically thin transition-metal dichalcogenides (TMDs), the optical response is primarily associated with excitons possessing in-plane (IP) dipoles, commonly referred to as bright exciton (BX). By contrast, excitonic states with out-of-plane (OP) dipoles in TMD monolayers (MLs) are of extremely small magnitude and optically almost inactive, and are classified as spin-forbidden dark excitons or ``grey'' excitons (GX).\cite{robert2020measurement} TMD heterostructures can support OP excitons, but achieving uniform interlayer coupling and significant OP dipoles remains a critical challenge.\cite{rivera2015observation,unuchek2018room} This intrinsic optical anisotropy has long made the realization of a truly omnidirectional absorber based on a standalone 2D layer appear unlikely.

To overcome this limitation, current strategies often rely on hybridizing 2D materials with complex photonic architectures, such as plasmonic metasurfaces,\cite{lin2020structured, li2014metamaterial} high-$Q$ optical cavities,\cite{pan2020narrowband, zhu2018angle} or frequency-selective surfaces.\cite{sui2015topology} These approaches achieve angle-insensitive absorption by engineering the external photonic environment. While effective, such strategies typically require sophisticated nanofabrication and offer limited tunability. A more appealing route would be a materials-intrinsic mechanism in which excitons simultaneously provide active IP and OP optical channels, thereby enabling wide-angle optoelectronic operation in a simpler and more scalable manner.

In this work, we reveal that a 2D group-III monochalcogenide GaSe defies these conventional limits, acting as an intrinsic all-angle absorber in its standalone form. By performing first-principles-based computations of the exciton spectra of GaSe-MLs and bilayers (BLs), we demonstrate that atomically thin group-III GaSe possesses comparable OP and IP excitonic dipoles, effectively overcoming the traditional optical polarization anisotropy of 2D systems. This near-isotropy is rooted in the distinct band symmetry of GaSe,\cite{dresselhaus2007group} which renders its OP band-edge transition intrinsically bright, while spin-orbit coupling (SOC) supplies a comparable IP channel.\cite{antonius2018orbital, li2015symmetry} The electron-hole exchange interaction (EHEI), in turn, sets the energy separation between the OP and IP exciton branches, which we subsequently tune through dielectric screening and layer number. This discovery challenges the long-standing assumption that the directional optical properties of low-dimensional materials are intrinsically limited by their reduced geometric symmetries.


\section{Results and Discussion}
\subsection{Electronic band structure}

The electronic band structures of 2D GaSe-ML and BLs are calculated by using the {\it ab-initio} package, Quantum ESPRESSO,\cite{giannozzi2017advanced} to solve the Kohn-Sham (KS) equation, $H _{KS} \vert \psi _{n , \mathbf{k}} \rangle = \epsilon _{n , \mathbf{k}} \vert \psi _{n , \mathbf{k}} \rangle$, based on density functional theory (DFT), implemented with the Perdew–Burke–Ernzerhof (PBE) functional and the consideration of spin-orbit coupling (SOC), where $H _{KS}$ denotes the KS Hamiltonian, $\vert \psi_{n , \mathbf{k}} \rangle$ is the KS orbital, and $\epsilon _{n , \mathbf{k}}$ is the eigenenergy of the KS orbital (see Methods for computational details). Figure~\ref{fig1}(a)--(c) depict the crystal structures of GaSe-ML, $\varepsilon$- and $\beta$-stacked GaSe-BLs considered in this work, respectively. The $\varepsilon$- and $\beta$-stacking configurations are known as two of the most energetically stable and extensively studied stacking phases for few-layer GaSe.\cite{lim2020polytypism, budweg2019control} To balance the numerical cost and accuracy, we employ the rigid scissor operator to align the DFT-underestimated energy band gap to the GW-corrected values of 3.7~eV and 3.0~eV for the ML and the BLs, respectively, as reported by Refs.~\citenum{cao2015tunable, jia2024quasiparticle}.

Figure~\ref{fig1}(d)--(f) show the DFT-calculated electronic band structures of the GaSe-ML and the $\varepsilon$- and $\beta$-stacked GaSe-BLs, respectively. The conduction-band minima (CBM) of 2D GaSe (both ML and BLs) lie at the zone-center ($\Gamma$-point) of the Brillouin zone, whereas the valence bands exhibit flat, sombrero-like dispersions, with the valence-band maxima (VBM) displaced from $\Gamma$ along the $\Gamma$--K direction. Such a peculiar sombrero-like dispersion of the topmost valence band features a van Hove singularity in the electronic density of states (DOS), which underlies a variety of correlated phenomena in group-III monochalcogenides, such as doping-induced ferromagnetism,\cite{cao2015tunable} enhanced thermoelectricity,\cite{wickramaratne2015electronic} and anomalous electronic transport.\cite{das2019charged}

The influence of SOC on the electronic band dispersion of 2D GaSe is relatively limited, inducing only a subtle spin splitting in the bands along the \(\Gamma \)–K path. Despite this weak SOC effect on the band dispersion, the SOC strongly impacts the optical selection rules of GaSe. As previously reported in Refs.~\citenum{li2015symmetry, ben2018valence}, SOC in 2D GaSe fosters the hybridization of the predominantly \(p_{z}\)-like valence band-edge state with deeper \(p_{x,y}\)-like states, thereby inducing the emergence of an IP transition dipole moment in the lowest states. This SOC-induced IP dipole of optical transition is anticipated to be particularly pronounced in the monolayer limit, where the energy separation between the relevant $p_z$- and $p_{x,y}$-like valence states is minimized.\cite{jia2024quasiparticle,magorrian2017spin}

\subsection{Theory and computational methodology for excitons}

Based on the DFT-calculated Bloch states and band structures, an exciton state with band index $S$ and center-of-mass (CoM) momentum $\hbar \mathbf{Q}$ can be written as
\begin{equation}
	\big\vert S, \mathbf{Q} \big\rangle = \frac{1}{\sqrt{\Omega}} \sum _{v c \mathbf{k}} A _{S, \mathbf{Q}} (v c \mathbf{k}) \; \hat{c} ^{\dagger} _{c, \mathbf{k} + \mathbf{Q}} \, \hat{h} ^{\dagger} _{v, -\mathbf{k}} \, | GS \rangle,
	\label{X_state}
\end{equation}  
where \(\hat{c} ^{\dagger} _{c, \mathbf{k} + \mathbf{Q}}\) and \(\hat{h} ^{\dagger} _{v, -\mathbf{k}}\) are the creation operators for an electron in the conduction band \(c\) with the energy \(\epsilon _{c, \mathbf{k} + \mathbf{Q}}\) and a hole in the valence band \(v\) with the energy \(- \epsilon _{v, \mathbf{k}}\), respectively, \(| GS \rangle\) denotes the many-body ground state of the system, \(\Omega\) is the area of the system, and \(A _{S, \mathbf{Q}} (v c \mathbf{k})\) represents the amplitude of the {\it e-h} configuration \( \hat{c} ^{\dagger} _{c, \mathbf{k} + \mathbf{Q}} \, \hat{h} ^{\dagger} _{v, -\mathbf{k}} \, | GS \rangle \).
The energy \(E ^{X} _{S, \mathbf{Q}}\) of the exciton state $\vert S, \mathbf{Q} \rangle$ in Eq.~\eqref{X_state} is determined by solving the Bethe--Salpeter equation (BSE)\cite{peng2019distinctive, lo2021full, rohlfing1998electron, hanke1979many, PhysRevB.92.245123} 
\begin{equation}
\label{BSE}
\left[ \epsilon _{c , \mathbf{k} + \mathbf{Q}} - \epsilon _{v , \mathbf{k}} \right] A _{S ,\mathbf{Q}} (v c \mathbf{k}) + \sum _{v' c' \mathbf{k}'} U _{\mathbf{Q}} (v c \mathbf{k} , v' c' \mathbf{k}') \; A _{S , \mathbf{Q}} (v' c' \mathbf{k}') = E ^{X} _{S , \mathbf{Q}} \; A _{S , \mathbf{Q}}(v c \mathbf{k}),
\end{equation}  
where \(U _{\mathbf{Q}} (v c \mathbf{k}, v' c' \mathbf{k}') = - V _{\mathbf{Q}} ^{d} (v c \mathbf{k}, v' c' \mathbf{k}') + V _{\mathbf{Q}} ^{x} (v c \mathbf{k}, v' c' \mathbf{k}')\) is the {\it e-h} Coulomb kernel composed of the screened direct term
\begin{equation}
\label{direct_term} V _{\mathbf{Q}} ^{d} (v c \mathbf{k}, v' c' \mathbf{k}')
= \int d ^{3} \mathbf{r} _{1} \, d ^{3} \mathbf{r}_{2} \;
\psi ^{*} _{c , \mathbf{k} + \mathbf{Q}} (\mathbf{r} _{1}) \\
\psi _{v , \mathbf{k}} (\mathbf{r} _{2})
W (\mathbf{r} _{1}, \mathbf{r} _{2})
\psi ^{*} _{v' , \mathbf{k}'} (\mathbf{r} _{2})
\psi_{c' , \mathbf{k}' + \mathbf{Q}} (\mathbf{r} _{1})
\end{equation}
and the unscreened exchange term
\begin{equation}
\label{exchange_term}
V _{\mathbf{Q}} ^{x} (v c \mathbf{k},  v' c' \mathbf{k}')
= \int d ^{3} \mathbf{r} _{1} \, d ^{3} \mathbf{r} _{2} \;
\psi ^{*} _{c , \mathbf{k} + \mathbf{Q}} (\mathbf{r} _{1}) \\
\psi _{v , \mathbf{k}} (\mathbf{r} _{1})
V (\mathbf{r} _{1} - \mathbf{r} _{2})
\psi ^{*} _{v' , \mathbf{k}'} (\mathbf{r} _{2})
\psi _{c' , \mathbf{k}' + \mathbf{Q}} (\mathbf{r} _{2}),
\end{equation}
where $V (\mathbf{r} _{1} - \mathbf{r} _{2}) = \frac{e ^{2}}{4 \pi \varepsilon _{0} \vert \mathbf{r} _{1} - \mathbf{r}_{2} \vert}$ and $W (\mathbf{r} _{1}, \mathbf{r} _{2}) = \int d ^{3} \mathbf{r}' \, \varepsilon ^{-1} (\mathbf{r} _{1}, \mathbf{r}')\, V(\mathbf{r}' - \mathbf{r} _{2})$ are the bare and screened Coulomb potential energy, respectively, $e = - \vert e \vert$ denotes the electron charge, $\varepsilon _{0}$ is the vacuum permittivity, and $\varepsilon ^{-1} (\mathbf{r} _{1}, \mathbf{r}')$ is the inverse dielectric function of a 2D material surrounded by the dielectric environment. 
In this work, the dielectric screening for an exciton in a 2D layer surrounded by a multilayer dielectric environment is evaluated by using the semi-classical theory of Refs.~\citenum{trolle2017model, li2023key}.

To establish the DFT-based BSE, we wannierize the DFT-calculated Bloch states using the Wannier90 package,\cite{mostofi2008wannier90} and formulate the BSE in Eq.~\eqref{BSE} within the Wannier tight-binding (WTB) scheme in the basis of maximally localized Wannier functions (MLWFs). Our in-house DFT-based BSE solver for 2D materials, named {\it WannierBSE}, has been validated in a series of previous studies\cite{peng2019distinctive, lin2023essential, li2023key, gomez2024enhanced, lo2021full,peng2022tailoring} and was recently released as an openly accessible package.\cite{wannierbse} Further technical details of {\it WannierBSE} relevant to this work are provided in the Methods section. 

From the exciton state $\vert S , \mathbf{Q} \rangle$ obtained by solving Eq.~\eqref{BSE}, the transition dipole moment of the exciton can be expressed as   
\begin{equation}
	\mathbf{D} ^{X} _{S, \mathbf{Q}} = \frac{1}{\sqrt{\Omega}} \sum_{v c \mathbf{k}} A _{S, \mathbf{Q}} (v c \mathbf{k}) \; \mathbf{d} _{v , \mathbf{k}; c , \mathbf{k}},
	\label{X_dipole}
\end{equation}
where  
\[
\mathbf{d} _{v , \mathbf{k} ; c , \mathbf{k}} = e \langle \psi _{v , \mathbf{k}} | \mathbf{r} | \psi _{c , \mathbf{k}} \rangle
\]
is the single-particle transition dipole moment. Further details of the calculation of $\mathbf{d} _{v , \mathbf{k} ; c , \mathbf{k}}$ are provided in Supporting Information, Note~S2.
Based on Eq.~\eqref{X_dipole} and the optical selection rules, the exciton states are labeled $S = \text{ZX, LX, TX, DX}$, corresponding to a bright exciton (BX) with a $z$-oriented OP dipole, a BX with a longitudinal IP dipole, a BX with a transverse IP dipole, and a dark exciton (DX) with a vanishing dipole moment, respectively.

Note that $\mathbf{D} ^{X} _{S, \mathbf{Q}}$ is determined not only by $\mathbf{d} _{v , \mathbf{k}; c , \mathbf{k}}$, but also by the momentum-space exciton wave function, $A _{S, \mathbf{Q}} (v c \mathbf{k})$. While $\mathbf{d} _{v , \mathbf{k} ; c , \mathbf{k}}$ is an intrinsic material property, the exciton wave function $A _{S, \mathbf{Q}} (v c \mathbf{k})$ is sensitive to changes in the surrounding dielectric environment and the thickness of the 2D material. Therefore, varying the surrounding dielectric materials or the thickness of the 2D material enables fine-tuning of the exciton wave function $A _{S, \mathbf{Q}} (v c \mathbf{k})$ and, in turn, the exciton dipole moment $\mathbf{D} ^{X} _{S, \mathbf{Q}}$, thereby modifying the resulting angle-dependent optical absorption.

\subsection{Excitonic band structures and dipole moments}

Figure~\ref{fig2}(a) presents the calculated exciton band dispersions, $E ^{X} _{S, {\mathbf{Q}}}$, of a GaSe-ML, based on the DFT-calculated electronic band structure shown in Figure~\ref{fig1}(d). Defining exciton binding energy as the difference between the lowest direct band-to-band transition energy at $\mathbf{k} = \mathbf{0}$ ($\Gamma$-point) and the energy of exciton with $\mathbf{Q} = \mathbf{0}$ ($\Gamma _{\text{X}}$-point), i.e., $E _{S} ^{b} = \left( \epsilon _{c , \mathbf{k} + \mathbf{Q} = \mathbf{0}} - \epsilon _{v, \mathbf{k} = \mathbf{0}} \right) - E ^{X} _{S, \mathbf{Q} = \mathbf{0}}$, we obtain $E _{S = \text{LX/TX}} ^{b} \approx 0.67 ~ \mathrm{eV}$, which is consistent with the GW--BSE results reported by Antonius \textit{et al.}~.\cite{antonius2018orbital} 

In Figure~\ref{fig2}(a), we first note that the exciton bands over a wide $\mathbf{Q}$-range exhibit sombrero-like dispersions, inherited from the valence band dispersion. The exciton ground state is therefore located at a finite momentum, which may facilitate phonon-assisted emission, as demonstrated for the isostructural InSe-ML.\cite{paylaga2024monolayer} We next observe that the $\text{ZX}$ states lie energetically far above the other exciton states, with an energy separation of $\Delta _{\text{ZX-DX}} = 129.1$ meV at the $\Gamma _{\text{X}}$ point. This large upward shift originates from the strong OP dipoles carried by the $\text{ZX}$ excitons in GaSe, which give rise to a pronounced repulsive electron-hole exchange interaction (EHEI).

Figure~\ref{fig2}(b)-(d) present magnified views of the fine-structured exciton band dispersions around the $\Gamma _{\text{X}}$-point (the dashed cyan rectangle in Figure~\ref{fig2}(a)), where optical absorption occurs within the light cone (the orange-shaded region). The color scale of the filled circles on the exciton bands encodes the magnitudes of the OP (white--red) and IP (white--blue/white--green) dipole components of the exciton states. 
In Figure~\ref{fig2}(c) and (d), the blue and green circles denote the longitudinal and transverse IP dipole components, respectively. Whereas the photo-excitations of bulk GaSe are governed by OP-dipole transitions,\cite{xiao2019dipole} as also observed for few-layer InSe,\cite{brotons2019out} the reduced dimensionality of the GaSe-ML gives rise to significant IP exciton dipoles comparable in magnitude to the OP dipole. This behavior originates from the pronounced SOC in 2D GaSe, which enhances the valence band edge orbital mixing and redistributes the oscillator strength between the OP and IP channels.\cite{li2015symmetry, ben2018valence, antonius2018orbital} 
In the light-cone regime, the four lowest exciton bands exhibit markedly distinct dispersions and dipole orientations in three-dimensional space relative to the in-plane exciton wave vector $\mathbf{Q}$ (Figure~\ref{fig3}(a)--(d)). The DX states possess vanishing exciton dipoles, and their dispersions simply exhibit downward parabolic behavior inherited from the sombrero-like valence-band structure in the long-wavelength limit. A similar downward parabolic dispersion is found for the TX states, despite their finite transverse IP dipoles, $\mathbf{D} _{TX, \mathbf{Q}} ^{X} \perp \mathbf{Q}$. By contrast, the LX states, characterized by longitudinal IP dipoles parallel to $\mathbf{Q}$ ($\mathbf{D} _{LX, \mathbf{Q}} ^{X} \parallel \mathbf{Q}$), exhibit a quasi-linear dispersion in the vicinity of the $\Gamma _{\text{X}}$-point, owing to the linearly $\mathbf{Q}$-dependent long-range EHEI.\cite{qiu2015nonanalyticity, yu2014dirac}
At $\mathbf{Q} = \mathbf{0}$, the dipole-allowed TX and LX excitons are shifted upward in energy by approximately $0.2$~meV relative to the DX exciton due to the short-range EHEI. Except for the ZX band, the dispersions and energy ordering of the DX, LX, and TX bands in GaSe-ML resemble, to some extent, those in W-based TMD-MLs such as WSe$_2$.\cite{qiu2015nonanalyticity, peng2019distinctive}

\subsection{Angle-dependent optical absorptions of 2D excitons}

To simulate the angle-dependent absorption, we consider an oblique incident plane-wave light with the wave vector,
\begin{equation}
	\begin{aligned}\label{q_spherical_coordinates}
		\mathbf{q} 
		&= q _{\nu} \! 
		\left(
		  \sin \theta _{\nu} \cos \phi _{\nu} \, \hat{\mathbf{x}}
		+ \sin \theta _{\nu} \sin \phi _{\nu} \, \hat{\mathbf{y}}
		+ \cos \theta _{\nu} \, \hat{\mathbf{z}}
		\right) \\
		& \equiv \mathbf{q} _{\parallel} + q _{z} \, \hat{\mathbf{z}},
	\end{aligned}
\end{equation}
where $\theta _{\nu}$ and $\phi _{\nu}$ denote the polar and azimuthal angles, respectively, in spherical coordinates. For convenience in discussing optical absorption, we introduce the incidence angles $( \theta _{i} , \phi _{i} )$, defined by $\theta _{\nu} = \pi - \theta _{i}$ and $\phi _{\nu} = \phi _{i} + \pi$. This convention describes a light beam propagating downward toward the material plane, as illustrated schematically in Figure~\ref{fig3}(e). The polarization vector of a plane-wave lies perpendicular to its propagation direction and can be expanded in the orthonormal polarization basis $\hat{\mathbf{\varepsilon}} _{\mathbf{q} , \lambda = 1} = \cos\theta_\nu \left( \cos\phi_\nu \, \hat{\mathbf{x}} + \sin\phi_\nu \, \hat{\mathbf{y}} \right) - \sin\theta_\nu \, \hat{\mathbf{z}}$ and $\hat{\mathbf{\varepsilon}} _{\mathbf{q} , \lambda = 2} = -\sin\phi_\nu\hat{\mathbf{x}} + \cos\phi_\nu\hat{\mathbf{y}}$, corresponding to the TM and TE modes, respectively (see Figure~\ref{fig3}(e)).

According to time-dependent perturbation theory, the optical absorption rate for the exciton state $\vert S , \mathbf{Q} \rangle$ induced by a plane-wave excitation light source with polarization $\hat{\mathbf{\varepsilon}} _{\mathbf{q} , \lambda}$ is given by 
\begin{align}\label{Fermis_golden_rule}
I _{S , \mathbf{Q}} ^{\mathbf{q} , \lambda}
= \frac{2\pi}{\hbar}
\left|
M ^{\mathbf{q} , \lambda} _{S , \mathbf{Q}}
\right|^{2} 
\delta \left(E _{S , \mathbf{Q}}^X -\hbar \omega_{\mathbf{q}} \right) .
\end{align} 
The optical matrix element is defined as
\begin{equation}
	\begin{aligned}
		M ^{\mathbf{q} , \lambda} _{S , \mathbf{Q}}
		&\equiv
		\langle S , \mathbf{Q} |
		\hat{\tilde{H}}'_{\mathbf{q} , \lambda}
		|GS\rangle  \\
		& \propto
		\delta_{\mathbf Q,\mathbf q_{\parallel}}
		\left(
		\hat{\mathbf{\varepsilon}} _{\mathbf{q} , \lambda}
		\cdot
		\mathbf{D} _{S , \mathbf{Q}} ^{X \, *}
		\right),
	\end{aligned}
	\label{eq:optical_matrix_element}
\end{equation}
where $\tilde{H} _{\mathbf{q} , \lambda} ^{\prime} = \frac{|e|}{2 m _{0}} \mathbf{A} _{\mathbf{q} , \lambda} (\mathbf{r}) \cdot \mathbf{p}$ is the light-matter interaction Hamiltonian between an electron and a plane-wave light within the rotating wave approximation, while $\hat{\tilde{H}} _{\mathbf{q} , \lambda} ^{\prime}$ is the corresponding many-body operator.
The vector potential of the plane-wave is $\mathbf{A} _{\mathbf{q} , \lambda} (\mathbf{r} , t) = \mathbf{A} _{\mathbf{q} , \lambda} (\mathbf{r}) e ^{-i \omega _{\mathbf{q}} t}$, where $\mathbf{A} _{\mathbf{q} , \lambda} (\mathbf{r}) = A _{0} \, \hat{\mathbf{\varepsilon}} _{\mathbf{q} , \lambda} \, e ^{i \mathbf{q} \cdot \mathbf{r}}$, $A _{0}$ is a constant amplitude, $\omega _{\mathbf{q}} = c |\mathbf{q}|$ is the angular frequency, $\mathbf{p}$ is the linear momentum operator, $m _{0}$ is the electron rest mass, and $c$ is the speed of light. The electric-dipole approximation is used to evaluate Eq.~\eqref{eq:optical_matrix_element}.

Without loss of generality, we consider light with the wave vector defined in Eq.~\eqref{q_spherical_coordinates}, incident at angles $(\theta_{i} , \phi _{i})$ and polarized along $\hat{\mathbf{\varepsilon}} _{\mathbf{q} , \lambda}$ (see Figure~\ref{fig3}(e)), to have a finite spectral width.
Energy and momentum conservation, as imposed by Eq.~\eqref{Fermis_golden_rule} and Eq.~\eqref{eq:optical_matrix_element}, respectively, imply that the exciton state $| S , \mathbf{Q} _{i} \rangle$ is excited, where $\mathbf{Q} _{i} = - Q _{i} ( \cos \phi _{i} \, \hat{\mathbf{x}} + \sin \phi _{i} \, \hat{\mathbf{y}} )$ and $Q _{i}$ is determined by solving $E _{S , \mathbf{Q} _{i}} ^{X} = \hbar c Q _{i} / \sin \theta _{i}$.
The angle-dependent absorption rate $I ^{\lambda} _{S} (\theta _{i} , \phi _{i})$ for $| S , \mathbf{Q} _{i} \rangle$ is then obtained by integrating Eq.~\eqref{Fermis_golden_rule} over the frequency range of the incident light.\cite{griffiths2018quantum}

Based on the numerical results obtained from Eq.~\eqref{X_dipole}, the exciton dipoles in GaSe-ML and GaSe-BLs at small $| \mathbf Q |$, similar to those in TMD-MLs,\cite{qiu2015nonanalyticity} can be approximated as $\mathbf{D} _{LX , \mathbf{Q}} ^{X} \approx D _{LX} ^{X} \, \hat{\mathbf{Q}}$, $\mathbf{D} _{TX , \mathbf{Q}} ^{X} \approx D _{TX} ^{X} \, \hat{\mathbf{Q}}_{\perp}$, and $\mathbf{D} _{ZX , \mathbf{Q}} ^{X} \approx D _{ZX} ^{X} \, \hat{\mathbf{z}}$.
The corresponding angle-dependent absorption rates can be expressed as  $I ^{\lambda} _{ZX} (\theta _{i} , \phi _{i}) = \delta _{\lambda, 1} \; I _{ZX} (\theta _{i})$, $I ^{\lambda} _{LX} (\theta _{i} , \phi _{i}) = \delta _{\lambda, 1} \; I _{LX} (\theta _{i})$, and $I ^{\lambda} _{TX} (\theta _{i} , \phi _{i}) = \delta _{\lambda, 2} \; I _{TX} (\theta _{i})$, where 
\begin{align}
	I _{ZX} (\theta _{i})
	&= \mathcal{C} _{ZX} \left| D ^{X} _{ZX} \right| ^{2} \sin ^{2} \theta _{i} \; , \label{I_ZX}
\\
	I _{LX} (\theta _{i})
	&= \mathcal{C} _{LX} \left| D ^{X} _{LX} \right| ^{2} \cos ^{2} \theta _{i} \; , \label{I_LX}
\\
	I _{TX} (\theta _{i})
	&= \mathcal{C} _{TX} \left| D ^{X} _{TX} \right| ^{2} \; . \label{I_TX}
\end{align}
Here, $\hat{\mathbf{Q}} _{\perp} = - \sin \phi _{\mathbf{Q}} \, \hat{\mathbf{x}} + \cos \phi _{\mathbf{Q}} \, \hat{\mathbf{y}}$ is perpendicular to $\hat{\mathbf{Q}} = \cos \phi _{\mathbf{Q}} \, \hat{\mathbf{x}} + \sin \phi _{\mathbf{Q}} \, \hat{\mathbf{y}}$, and $\mathcal{C} _{S}$ is the on-resonance prefactor for exciton band $S$, with $\mathcal{C} _{ZX} \approx \mathcal{C} _{LX} \approx \mathcal{C} _{TX}$.

According to Eqs.~\eqref{I_ZX}--\eqref{I_TX}, the optical absorption of the ZX and LX bands strongly depends on the polar incidence angle $\theta _{i}$, whereas that of the TX band is nearly angle insensitive. The corresponding $\theta _{i}$-dependent absorption spectra of the ZX, LX, and TX bands in a free-standing GaSe-ML are shown in Figure~\ref{fig3}(f). The TX band exhibits nearly uniform optical absorption over all $\theta _{i}$. In contrast, the LX band exhibits a pronounced $\theta _{i}$-dependence, with maximum absorption at normal incidence ($\theta_{i} = 0 ^{\circ}$) and minimum absorption at grazing incidence ($\theta_{i} = 90 ^{\circ}$). Conversely, the absorption of the ZX band reaches its maximum at $\theta_{i} = 90 ^{\circ}$ and nearly vanishes at $\theta_{i} = 0^{\circ}$. Evidently, the LX and ZX bands dictate the anisotropy of the angle-dependent absorption in GaSe-MLs. Hereafter, we therefore focus on the angle-resolved absorption of the ZX and LX bands in 2D GaSe, including MLs and BLs under various dielectric environments.

To quantify the anisotropy in the angle-dependent absorption, we define the exciton dipole ratio $R \equiv \sqrt{I _{ZX} ^{\max} / I _{LX} ^{\max}} \approx \vert D _{ZX} ^{X} \vert / \vert D _{LX} ^{X} \vert$, i.e., the square root of the ratio of the maximal $\theta _{i}$-dependent absorption rates $I _{S} ^{\text{max}}$ of the ZX band ($I _{ZX} ^{\max} = I _{ZX} (\theta _{i} = 90 ^{\circ})$) to that of the LX band ($I _{LX} ^{\max} = I _{LX} (\theta _{i} = 0 ^{\circ})$). For realizing an all-angle absorber, a unity dipole ratio, $R=1$, is most ideal and desirable. 
Figure~\ref{fig4}(a) shows the exciton fine structure and the magnitudes of the exciton dipole moments of the low-lying states in a free-standing GaSe-ML. 
From Figure~\ref{fig4}(a), we obtain $R = 0.84$ for a free-standing GaSe-ML, which is much closer to unity than the value for a TMD-ML, e.g., $R \approx 0.03$ for MoS$_{2}$-ML. For comparison, the strongly IP-dominated $\theta _{i}$-dependent absorption of MoS$_{2}$-ML is shown in Figure~\ref{fig3}(g). Our first-principles-based simulation confirms that the optical absorption of GaSe-ML is not strongly constrained by its low-dimensional structure, enabling efficient light absorption over a broad range of incidence angles.

Since the optical response of bulk GaSe is known to be dominated by the OP transitions in the ZX band, with $R \gg 1$, as previously discussed in Refs.~\citenum{xiao2019dipole,liang1975optical}, thicker GaSe layers are expected to exhibit larger values of $R$. 
Combining them with the GaSe-ML could thus optimize the performance of broad-angle light-harvesting devices. To further optimize the isotropy of angular light harvesting, we investigate the exciton fine structures and angle-dependent absorption of 2D GaSe, including MLs and BLs surrounded by different dielectric materials.

\subsection{GaSe bilayers}
To investigate the angle-dependent optical absorption beyond the ML limit, we consider the $\varepsilon$- and $\beta$-stacked GaSe-BLs, two of the most extensively studied and experimentally feasible stacking phases of GaSe~.\cite{lim2020polytypism, budweg2019control} 
Figure~\ref{fig4}(b) shows the calculated fine structure and dipole moments of the low-lying exciton states of a free-standing $\varepsilon$-stacked GaSe-BL, featured by a significantly reduced splitting between the ZX and LX/TX bands and an enhanced OP dipole of the ZX state compared with GaSe-ML.
Notably, the OP dipole of the ZX state now exceeds the IP dipoles of the LX/TX states, yielding a dipole ratio $R=2.42$ greater than unity. The correspondingly OP-dominated angle-dependent absorption pattern of the free-standing $\varepsilon$-stacked GaSe-BL is shown in Figure~\ref{fig3}(h), with $R>1$. 
The $\beta$-stacked GaSe-BL exhibits very similar features of exciton fine structure and dipole moments, as shown in Figure~\ref{fig4}(c), with $R=2.35$, and the corresponding angle-dependent absorption pattern is shown in Figure~\ref{fig3}(i). 
Overall, the different stacking configurations barely affect the ratio $R$ of GaSe-BLs, whereas increasing the thickness of 2D GaSe from ML to BL changes $R$ substantially, driving it from below ($R<1$) to above ($R>1$) unity. These first-principles-based results for the first time reveal that 2D group-III monochalcogenides, including both GaSe-ML and -BLs, possess exceptionally comparable OP and IP exciton dipoles and tunable excitonic fine structures, suggesting them as an excellent 2D platform for front-end photonics such as all-angle light-harvesting absorbers.

\subsection{Engineering of dielectric environment}
The angular anisotropy in the optical absorption of 2D GaSe, which is weak in the ML but strong in the BLs, can be further fine-tuned and optimized by engineering the surrounding dielectric environment, whose non-local screening of the {\it e-h} interaction we treat following Ref.~\citenum{li2023key}.
Besides the free-standing configuration, we further consider the 2D GaSe encapsulated by hBN and $\text{Al}_{2} \text{O} _{3}$ dielectrics.\cite{birey1977thickness, piacentini2022stable, kim2016enhanced, uchiyama2019momentum} Figure~\ref{fig4}(d) presents the exciton fine structure and dipole moments of a GaSe-ML encapsulated by hBN. The hBN encapsulation (with dielectric constant $\varepsilon \approx 4.5$) enhances the dielectric screening, leading to the suppression of the OP dipole of the ZX state and the reduced dipole ratio to $R = 0.66$. Replacing the substrate and capping layers with the high-$\kappa$ dielectric, $\text{Al} _{2} \text{O} _{3}$ ($\varepsilon \approx 9.5$) (Figure~\ref{fig4}(g)), decreases the dipole ratio further to $R=0.53$, i.e., further below unity, and hence increases the anisotropy in the angle-dependent absorption of the GaSe-ML. 
By contrast, the same dielectric screening acts to \emph{fix} the anisotropy of the GaSe-BLs, whose dipole ratios $R$ lie above unity. 
Figure~\ref{fig4}(e) presents the exciton fine structure and dipole moments of the hBN-encapsulated $\varepsilon$-GaSe-BL, showing a reduced value of $R=2.00$, which is closer to unity than that of the free-standing $\varepsilon$-GaSe-BL ($R=2.42$). The $\text{Al} _{2} \text{O}_{3}$-encapsulated $\varepsilon$-GaSe-BL makes $R$ even closer to unity, i.e., $R=1.69$ (Figure~\ref{fig4}(h)). The $\beta$-stacked GaSe-BL follows the same trend, with the dipole ratio decreasing from $R = 1.89$ under hBN-encapsulation (Figure~\ref{fig4}(f)) to $R = 1.58$ under $\mathrm{Al} _{2} \mathrm{O} _{3}$-encapsulation (Figure~\ref{fig4}(i)). 
Figure~\ref{fig5} summarizes the predicted $R$ values of the GaSe-ML and -BLs, free-standing or encapsulated by different dielectrics. 
Taken together, the ratio $R$ can be tuned across unity, from $R = 0.53$ for an $\text{Al} _{2} \text{O} _{3}$-encapsulated ML to $R = 2.42$ for a free-standing $\varepsilon$-stacked BL, by jointly engineering the layer number and dielectric environment. This tunability enables the realization of a nearly isotropic ($R \approx 1$) all-angle absorber through an appropriate combination of layer thickness and dielectric encapsulation.

\section{Conclusion}
In summary, by performing first-principles-based calculations of the excitonic spectra, we have shown that atomically thin group-III GaSe hosts a distinctive exciton fine structure in which optically active OP and IP dipoles coexist with comparable magnitudes, thereby relaxing the pronounced optical anisotropy that characterizes most 2D semiconductors. 
This near-isotropy originates from the distinct symmetry of GaSe, which renders the OP band edge transition intrinsically bright. SOC then activates a comparable IP channel, while the EHEI governs the energy separation between the OP (ZX) and IP (LX/TX) exciton branches. As a result, the excitonic dipole ratio of the free-standing GaSe-ML, $R \approx \vert D _{ZX} ^{X} \vert / \vert  D_{LX} ^{X} \vert = 0.84$, lies remarkably close to the isotropic limit $R=1$, in stark contrast to the strongly IP-dominated response of TMD-MLs ($R \approx 0.03$ for MoS$_{2}$-ML). 
We have further demonstrated that $R$ can be continuously tuned across unity, from $R = 0.53$ to $2.42$, by jointly engineering the layer number (ML to BL) and the surrounding dielectric environment (hBN or $\text{Al}_{2} \text{O} _{3}$ encapsulation), allowing the on-demand optimization of a nearly angle-independent absorber. 
These findings establish 2D group-III monochalcogenides as an intrinsic material platform for omnidirectional light harvesting without the need for external photonic meta-architectures, challenging the conventional view that the directional optical response of low-dimensional semiconductors is inherently constrained by their reduced geometric dimensionality.We anticipate that a similar design principle extends to the broader family of group-III monochalcogenides, and their van der Waals heterostructures, opening a scalable route toward atomically thin, wide-angle photonic and optoelectronic devices.

\section{Experimental Section}
\subsection{Density functional theory calculations}
The DFT band structures and wave functions of MoS$_{2}$-ML, GaSe-ML, and GaSe-BLs were calculated using Quantum ESPRESSO.\cite{giannozzi2017advanced} The atomic positions and in-plane lattice constants were fully relaxed until the forces on all atoms were below 0.01~eV/\AA. A $12 \times 12 \times 1$ Monkhorst-Pack $\mathbf{k}$-grid\cite{monkhorst1976special,wisesa2016efficient} was used to ensure convergence. The Kohn-Sham equations were solved using the Perdew-Burke-Ernzerhof exchange-correlation functional\cite{perdew1996generalized} with norm-conserving pseudopotentials and spin-orbit coupling. The Grimme DFT-D3 dispersion correction with zero damping\cite{grimme2010consistent} was included to properly account for the interlayer van der Waals interactions governing the equilibrium interlayer spacing of $\varepsilon$-GaSe-BL and $\beta$-GaSe-BL. A plane-wave kinetic-energy cutoff of 100~Ry was employed, and a vacuum spacing of more than 20~\AA\ was introduced to suppress interactions between periodic images of the layers. The break condition for the self-consistent calculation was set to be $10 ^{-9}$~eV.

\subsection{Bethe-Salpeter equation for exciton spectra}
The exciton spectra were calculated using the theoretical framework established in our previous studies,\cite{peng2019distinctive,lin2023essential,li2023key,gomez2024enhanced,lo2021full,peng2022tailoring} based on our in-house BSE code, \textit{WannierBSE},\cite{wannierbse} developed for first-principles calculations of excitons in 2D materials.
Following the established procedure, we employed the Wannier90 package\cite{mostofi2008wannier90} to transform the DFT-calculated Bloch states into Wannier functions, from which the Kohn-Sham Hamiltonian was reconstructed within a tight-binding framework. By using advanced adaptive algorithm for the numerical integrations of Coulomb kernel in the Wannier tight binding scheme and parallelized techniques for matrix diagonalization, the DFT-based BSE was efficiently established and solved with significantly reduced computational cost.

\section*{Data Availability Statement}
The data supporting the findings of this study, including the DFT-calculated electronic band structures, exciton fine structures, and dipole moments underlying Figures~\ref{fig1} to \ref{fig5}, are available from the corresponding author upon reasonable request.

\noindent\textit{Code availability.} The in-house DFT-based BSE solver for 2D materials used in this work, \textit{WannierBSE}, is available at \url{https://github.com/WannierBSE}.

\section*{Supporting Information}
Supporting Information is provided at the end of this document.

\section*{Acknowledgements}
This work was financially supported by the National Science and Technology Council (NSTC) of Taiwan under Grants No. NSTC 114-2112-M-A49-016-MY2, NSTC 113-2112-M-A49-035-MY3, NSTC 113-2124-M-A49-008, NSTC 114-2923-M-A49-005-MY3, NSTC 115-2124-M-A49-003, and NSTC 115-2112-M-A49-018-MY2  as well as by the T-Star Center project ``Future Semiconductor Technology Research Center'' under Grant No. NSTC 113-2634-F-A49-008. 
The authors thank the National Center for High-Performance Computing (NCHC) in Taiwan for providing computational resources.

\section*{Author Contributions}
S.J.C. conceived and supervised the project. G.H.P. constructed the main theoretical framework and revised the manuscript.
V.K.D. performed the DFT and BSE calculations, analyzed the results, and wrote the manuscript.
G.H.P., J.D.L., P.Y.L., and W.H.L. contributed to the development of the \textit{WannierBSE} code and assisted with the exciton calculations.
G.H.P. further contributed to the theory of light-matter interactions and the analyses of the optical selection rules and resulting optical absorption spectra.
C.H.S. and C.H.C. participated in the discussion and interpretation of the results.
All authors discussed the results and commented on the manuscript.

\section*{Conflict of Interest}
The authors declare no conflict of interest.

\clearpage
\nolinenumbers
\section*{Figures and Figure Captions}

\refstepcounter{figure}
\label{fig1}

\begin{center}
\includegraphics[width=\linewidth]{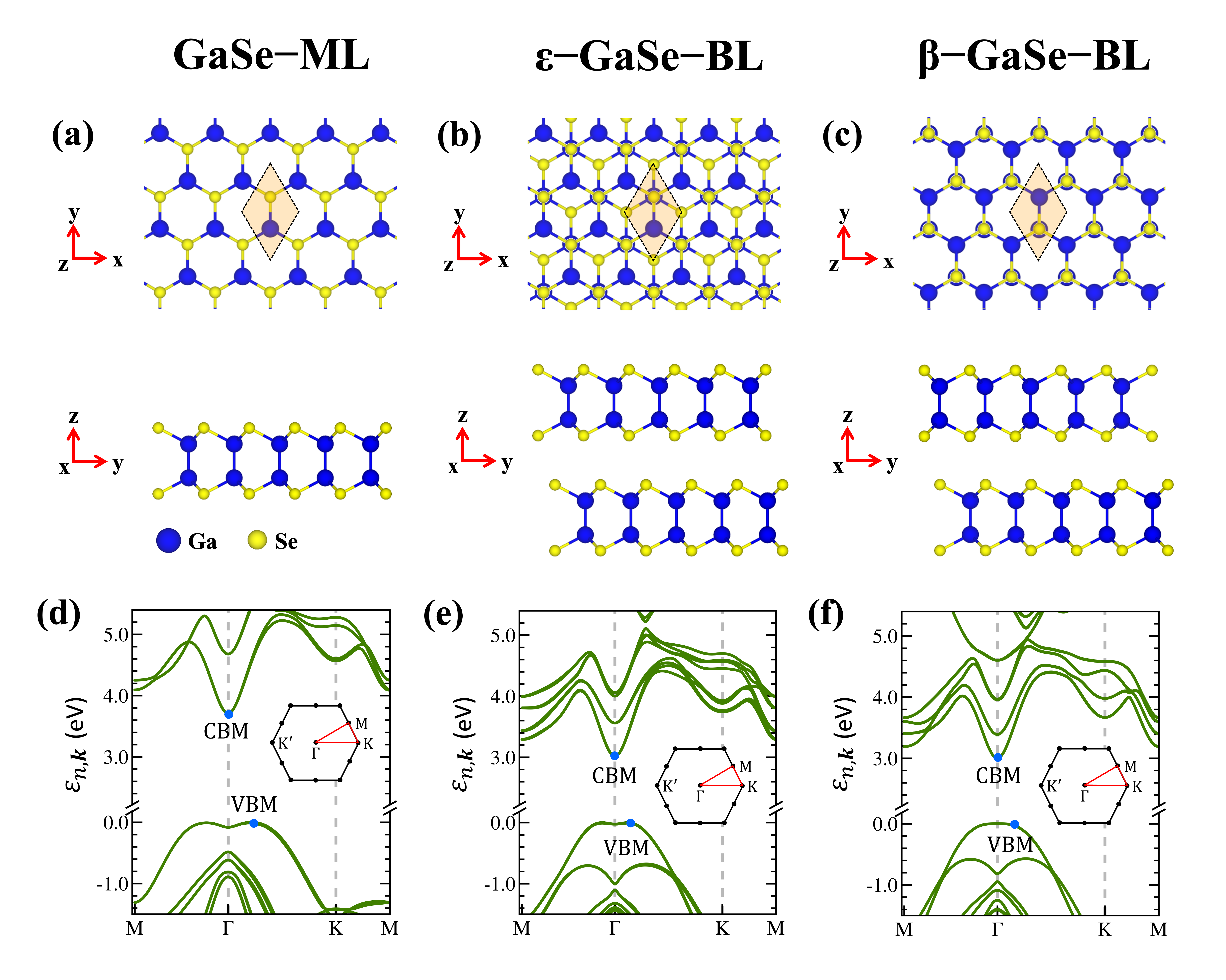}
\end{center}
\bigskip
\noindent\textbf{Figure~\thefigure. Atomic and electronic structures of 
monolayer (ML) and bilayer (BL) GaSe.} 
\textbf{(a)}--\textbf{(c)} Top (upper panels) and side (lower panels) views of \textbf{(a)} GaSe-ML, \textbf{(b)} $\varepsilon$-stacked GaSe-BL, and \textbf{(c)} $\beta$-stacked GaSe-BL. Blue and yellow spheres denote Ga and Se atoms, respectively. The shaded rhombus in each top view marks the unit cell, and the red arrows define the Cartesian coordinates. 
\textbf{(d)}--\textbf{(f)} DFT-calculated (PBE${+}$SOC) electronic band structures of \textbf{(d)} GaSe-ML, \textbf{(e)} $\varepsilon$-stacked GaSe-BL, and \textbf{(f)} $\beta$-stacked GaSe-BL. 
The insets show the high-symmetry paths (red lines) in the first Brillouin zone used for the band structure calculations. 
The energy axis is broken to display the valence and conduction bands in the same panel. 
Blue filled circles mark the conduction band minimum (CBM) at $\Gamma$-point and the valence band maximum (VBM) along the $\Gamma$--K path, highlighting the sombrero-like valence-band dispersion. 
The VBM is set to zero.

\clearpage
\refstepcounter{figure}
\label{fig2}

\begin{center}
\includegraphics[width=0.8\linewidth]{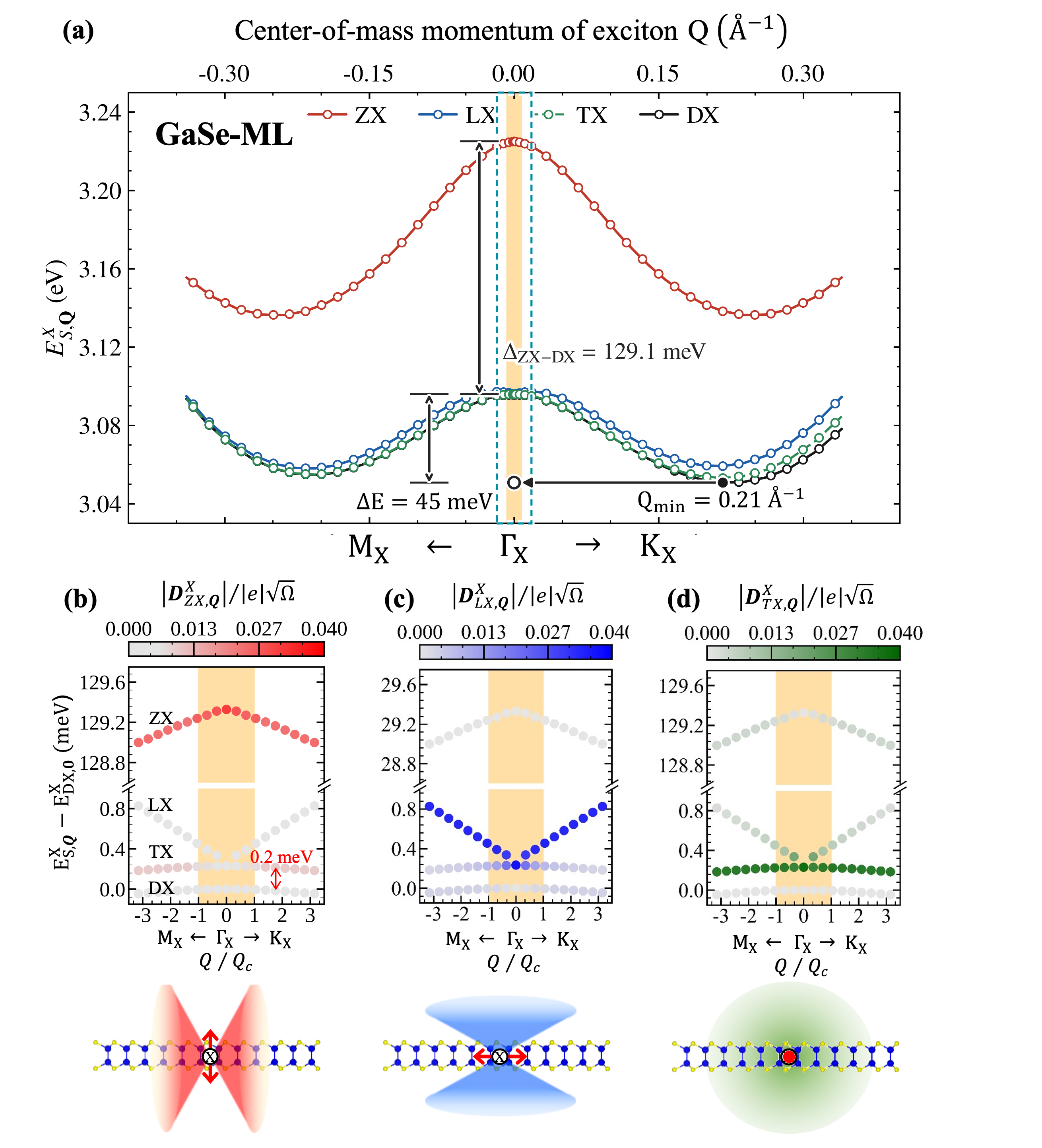}
\end{center}
\bigskip
\noindent\textbf{Figure~\thefigure. Exciton dispersion and dipole-resolved fine structure of a free-standing GaSe-ML.}
\textbf{(a)} Calculated exciton dispersions for the four lowest exciton states of a free-standing GaSe-ML along M$_{\text{X}}$--$\Gamma _{\text{X}}$--K$_{\text{X}}$ over a wide range of the center-of-mass momentum $Q = \vert \mathbf{Q} \vert$.  The orange area indicates the light-cone regime whose boundaries are located at $Q _{c} \equiv E _{DX, \mathbf{0}} ^{X} / \hbar c \sim 1.6 \times 10^{-3}$~$\text{\AA} ^{-1}$. The exciton ground state (the filled black circle) in the sombrero-like dispersion is located at finite-momentum $Q _{\text{min}} = 0.21$~$\text{\AA} ^{-1} $, with the small activation energy $\Delta E = 45$~meV to access the bright exciton states at $\Gamma _{\text{X}}$-point ($\mathbf{Q} = \mathbf{0}$), where the ZX state lies $\Delta _{\text{ZX}-\text{DX}} =129.1$~meV above the DX state.
\textbf{(b)} The exciton fine structure and band dispersions of the free-standing GaSe-ML in the vicinity of the light-cone region. The color scale of the red circles indicates the magnitude of the OP-dipole components of the exciton states. 
\textbf{(c)} and \textbf{(d)} Same exciton band structures as \textbf{(b)}, but marked with the blue and green circles to indicate longitudinal-IP-dipole and transverse-IP-dipole components of the exciton states, respectively. 
Schematics illustrate the angle-distributed absorption pattern of the OP-dipole exciton in \textbf{(b)} and of the IP-dipole excitons in \textbf{(c)} and \textbf{(d)}. 
Note that the binding energy of the optically active exciton at $\mathbf{Q} = \mathbf{0}$ in a free-standing GaSe-ML is predicted to be $E _{S = \text{LX/TX}} ^{b} \sim 0.67$ eV, reducing the energy gap from $E _{g} \sim 3.7$ eV to an exciton energy of $\sim 3.1$ eV, which lies close to the violet region of the visible spectrum.

\clearpage
\refstepcounter{figure}
\label{fig3}

\begin{center}
\includegraphics[width=\linewidth]{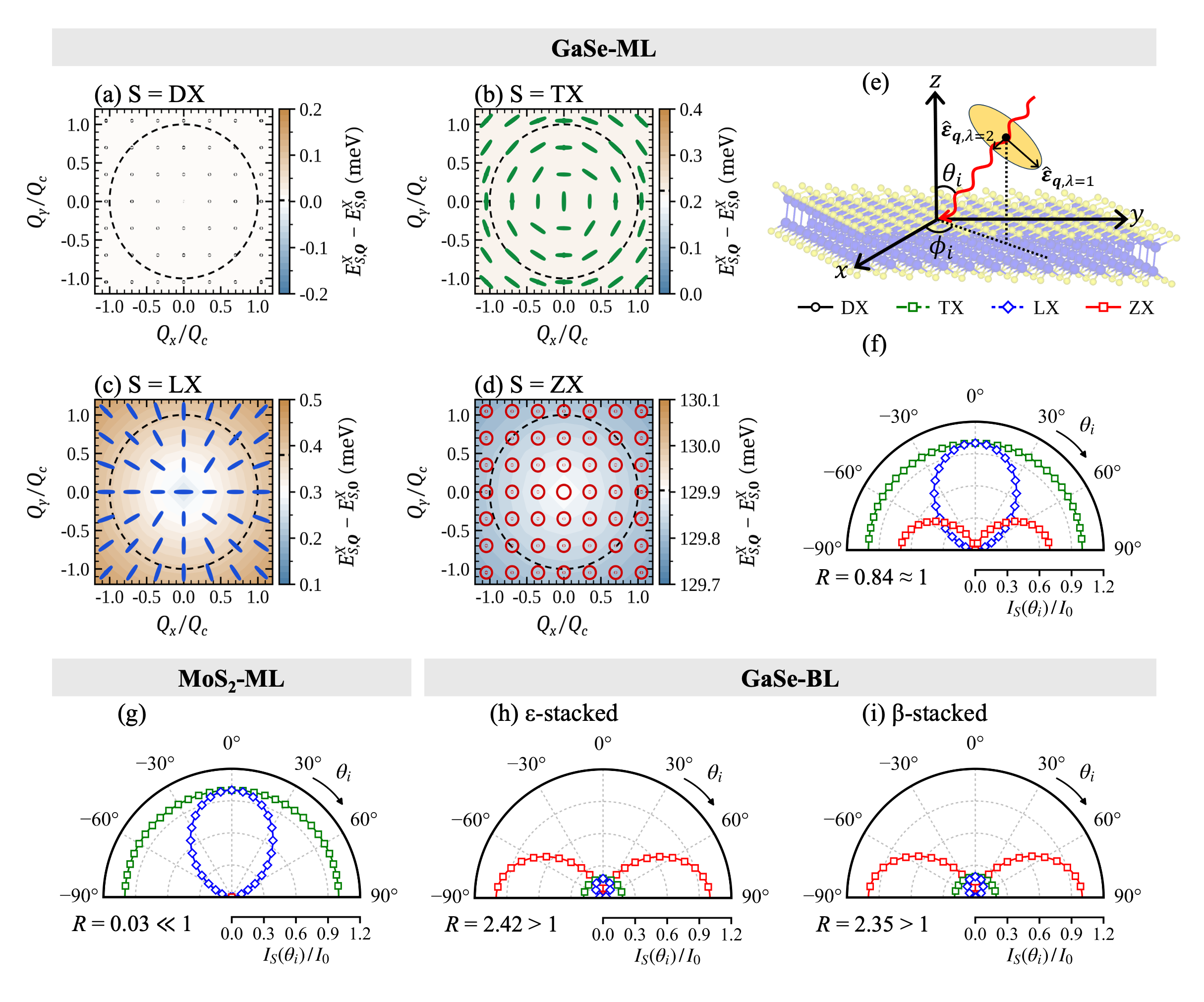}
\end{center}
\bigskip
\noindent\textbf{Figure~\thefigure. Exciton dipole orientations and the resulting angle-dependent optical absorption spectra}. 
\textbf{(a)}--\textbf{(d)} The $\mathbf{Q}$-dependent dipole moments $\mathbf{D} _{S, \mathbf{Q}} ^{X}$ of the finite-momentum \textbf{(a)} DX, \textbf{(b)} TX, \textbf{(c)} LX, and \textbf{(d)} ZX excitons in a free-standing GaSe-ML. The IP and OP dipoles are represented by arrows and circled dots, respectively. The background color gradients indicate the energy contours of the corresponding exciton bands, while the large black dashed circle marks the boundary of the light cone, defined by $Q = Q _{c}$. 
\textbf{(e)} Schematic representation of light absorption. On the transverse plane (yellow disk), the basis polarization vectors corresponding to the TM ($\lambda = 1$) and TE ($\lambda =2$) modes are shown. The obliquely incident light is characterized by the incident polar angle $\theta _{i}$ and azimuthal angle $\phi _{i}$.
\textbf{(f)}--\textbf{(i)} Polar plots of the normalized angle-dependent absorption spectra $I _{S} (\theta _{i}) / I _{0}$ of the DX (black), TX (green), LX (blue), and ZX (red) excitons for free-standing \textbf{(f)} GaSe-ML, \textbf{(g)} MoS$_{2}$-ML, \textbf{(h)} $\varepsilon$-GaSe-BL, and \textbf{(i)} $\beta$-GaSe-BL. 
The normalization factor is defined as $I _{0} = I _{LX} ^{\text{max}}$ in \textbf{(f)} and \textbf{(g)} and as $I _{0} = I _{ZX} ^{\text{max}}$ in \textbf{(h)} and \textbf{(i)}, corresponding to the largest $I _{S} ^{\text{max}}$ in each panel (see the definition of $I _{S} ^{\text{max}}$ in the text).
The radial coordinate represents the normalized absorption intensity.

\clearpage
\refstepcounter{figure}
\label{fig4}

\begin{center}
\includegraphics[width=\linewidth]{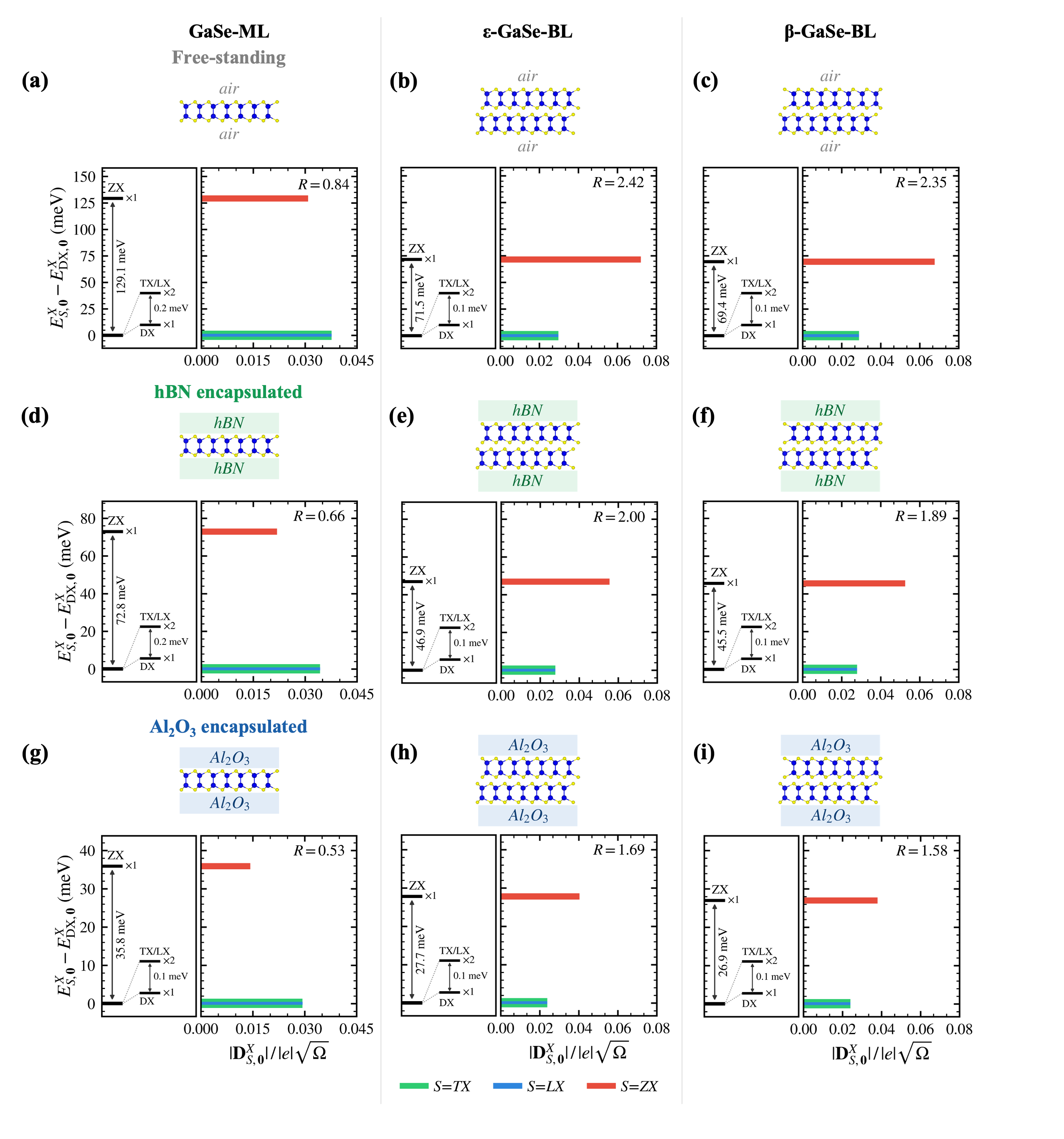}
\end{center}
\bigskip

\noindent\textbf{Figure~\thefigure. 
Exciton fine structures and dipole moments at $\mathbf{Q} = \mathbf{0}$ in 2D GaSe under various dielectric environments.}
The configurations are \textbf{(a)}--\textbf{(c)} free-standing, \textbf{(d)}--\textbf{(f)} hBN-encapsulated, and \textbf{(g)}--\textbf{(i)} $\mathrm{Al _{2} O _{3}}$-encapsulated. 
From left to right, the columns correspond to \textbf{(a)}, \textbf{(d)}, and \textbf{(g)} GaSe-ML, \textbf{(b)}, \textbf{(e)}, and \textbf{(h)} $\varepsilon$-GaSe-BL, and \textbf{(c)}, \textbf{(f)}, and \textbf{(i)} $\beta$-GaSe-BL. 
In each panel, the top schematic depicts the dielectric configuration, the bottom-left diagram shows the exciton fine structure, $E _{S, \mathbf{Q} = \mathbf{0}} ^{X} - E _{DX, \mathbf{Q} = \mathbf{0}} ^{X}$, including the low-lying IP-active manifold (TX and LX) with two-fold degeneracy ($\times 2$) and the OP-active exciton (ZX) without degeneracy ($\times 1$), and the bottom-right bar chart shows the exciton dipole moment $| \mathbf{D} _{S , \mathbf{Q} = \mathbf{0}} ^{X} |$ for $S = TX$ (green), $S = LX$ (blue), and $S = ZX$ (red).

\clearpage
\refstepcounter{figure}
\label{fig5}

\begin{center}
\includegraphics[width=\linewidth]{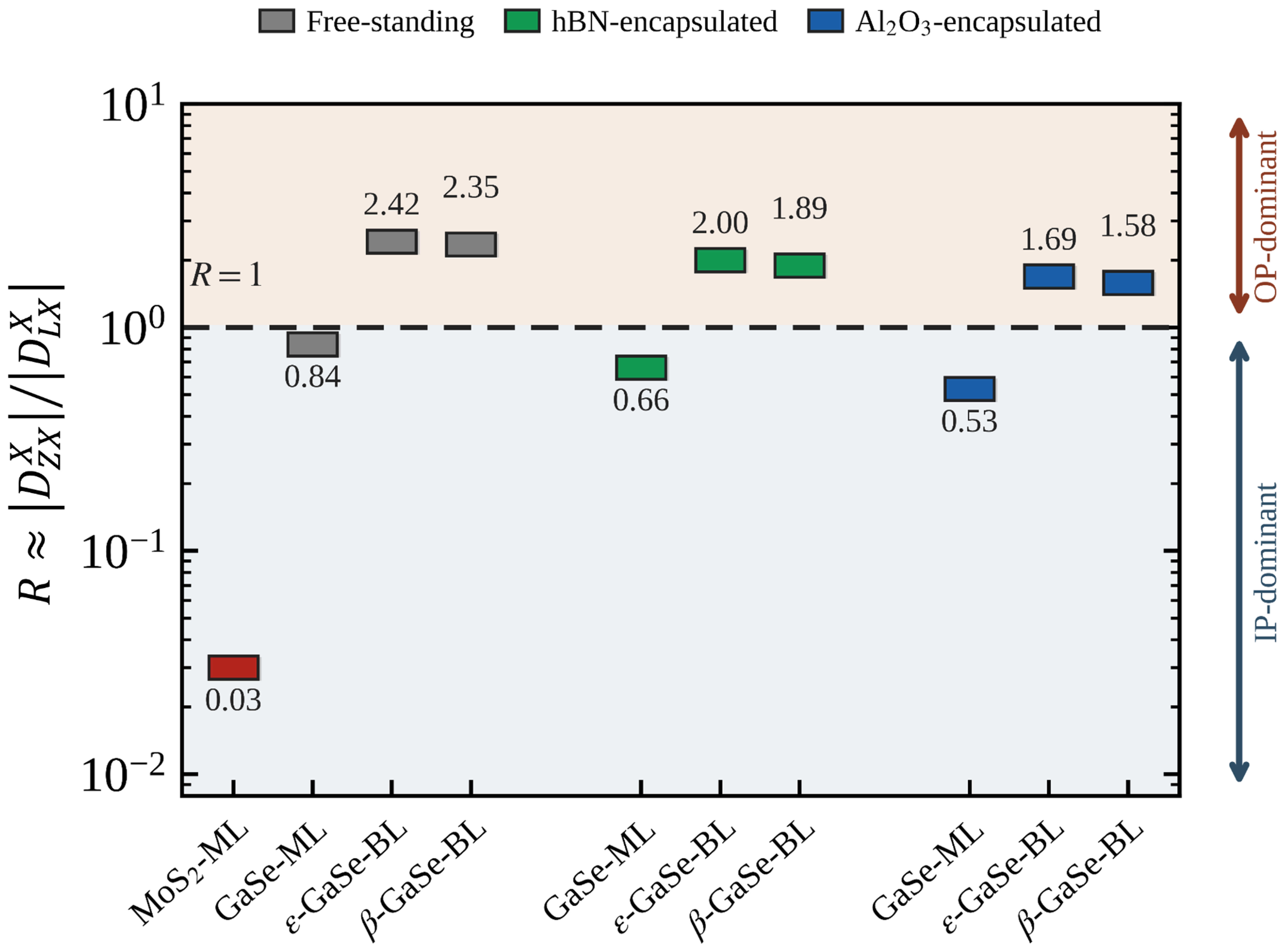}
\end{center}
\bigskip

\noindent\textbf{Figure~\thefigure. Excitonic dipole ratio across layer number and dielectric environment.} 
Excitonic dipole ratio, $R \approx \vert D ^{X} _{\mathrm{ZX}} \vert / \vert D ^{X} _{\mathrm{LX}} \vert$, quantifying the relative magnitudes of the OP (ZX) and IP (LX) exciton dipoles of the 2D GaSe systems, extracted from the $\mathbf{Q} = \mathbf{0}$ exciton fine structures in Figure~\ref{fig4} and plotted on a logarithmic scale. 
Each rectangle represents one system. The rectangles are grouped according to the dielectric environment and color-coded as free-standing (gray), hBN-encapsulated (green), and $\mathrm{Al_{2} O_{3}}$-encapsulated (blue), with each group containing GaSe-ML, $\varepsilon$-GaSe-BL, and $\beta$-GaSe-BL.
The horizontal dashed line at $R = 1$ marks the isotropic absorption limit and separates the OP-dominant (upper, warm-tinted) and IP-dominant (lower, cool-tinted) regimes, as indicated by the two double-headed arrows on the right. 
The deviation of $R$ from unity reflects the anisotropy of the angle-dependent absorption. 
Increasing the dielectric screening decreases $R$, driving the ML away from unity while bringing the BLs closer to it, whereas the $\varepsilon$- and $\beta$-stacked GaSe-BLs exhibit similar ratios. 
The dipole ratio of a free-standing MoS$_{2}$-ML ($R \approx 0.03$), shown as a red rectangle for comparison, highlights the strongly IP-dominant character of a representative TMD-ML.

\clearpage
\nolinenumbers
\setcounter{equation}{0}
\section*{Supporting Information}
	\subsection*{Note S1: Wannier tight-binding model}
		
	To reduce the computational cost of the subsequent excitonic spectrum calculations, we employed the Wannier90 package \cite{mostofi2008wannier90} as a post-processing tool to transform the DFT-calculated Bloch states into a set of maximally localized Wannier functions (MLWFs). In the Wannier representation, the Bloch states can be expressed as
	\begin{equation}\label{Bloch_state}
		\psi _{n , \mathbf{k}} (\mathbf{r}) = \frac{1}{\sqrt{N}} \sum_{i = 1} ^{N _{b}} C _{i} ^{(n)} (\mathbf{k}) \sum _{\mathbf{R}} e ^{i \mathbf{k} \cdot \mathbf{R} } W _{i , \mathbf{R}} (\mathbf{r}) ,
	\tag{S1}
	\end{equation}
	where $n$ is the band index, $\mathbf{k}$ is the Bloch wave vector, $N$ is the number of unit cells in the system, $N _{b}$ is the number of bands considered, $C _{i} ^{(n)} (\mathbf{k})$ is the complex expansion coefficient, and $W _{i , \mathbf{R}} (\mathbf{r})$ is the Wannier function labeled by the basis index $i$ and lattice vector $\mathbf{R}$. Based on Eq.~\eqref{Bloch_state}, the Kohn-Sham equation can be recast in the Wannier basis as
	\begin{equation}\label{TB_eigen_eq}
		\sum _{j = 1} ^{N _{b}} [H _{i , j} (\mathbf{k}) - \epsilon _{n , \mathbf{k}} \delta _{i , j}] C _{j} ^{(n)} (\mathbf{k}) = 0,
	\tag{S2}
	\end{equation}
	where $H _{i , j} (\mathbf{k}) = \sum _{\mathbf{R}} e ^{i \mathbf{k} \cdot \mathbf{R}} H _{i , j} (\mathbf{R})$ is the element of the tight-binding Hamiltonian matrix, $H _{i , j} (\mathbf{R}) \equiv \langle W_{i , \mathbf{0}} | H ^{KS} | W _{j , \mathbf{R}} \rangle$ is the hopping parameter, and $H ^{KS}$ is the Kohn-Sham Hamiltonian. Diagonalizing $H (\mathbf{k})$ in Eq.~\eqref{TB_eigen_eq} yields the band energies $\epsilon _{n , \mathbf{k}}$ and the corresponding expansion coefficients $C _{i} ^{(n)} (\mathbf{k})$. The resulting band structures of the 2D GaSe systems are shown in Figures~1(d)--(f) of the main text.

	\subsection*{Note S2: Single-particle transition dipole moment}
		
	Following the Wannier tight-binding model introduced in Supporting Information, Note~S1, the single-particle transition dipole moment \(\mathbf{d} _{v , \mathbf{k} ; c , \mathbf{k}} = e \langle \psi _{v , \mathbf{k}} | \mathbf{r} | \psi _{c , \mathbf{k}} \rangle\) was evaluated as
	\begin{equation}
		\begin{aligned}\label{sp_dipole}
			\mathbf{d} _{v , \mathbf{k} ; c , \mathbf{k}} 
			= \frac{e}{\epsilon _{v , \mathbf{k}} - \epsilon _{c , \mathbf{k}}}
			\sum _{i , j} C ^{(v) *} _{i} (\mathbf{k}) \, C ^{(c)} _{j} (\mathbf{k})
			\sum _{\mathbf{R}} e ^{i \mathbf{k} \cdot \mathbf{R}} \left[ \mathbf{F} ^{\rm intra} _{i , j} (\mathbf{R}) + \mathbf{F} ^{\rm inter} _{i , j} (\mathbf{R}) \right],
		\end{aligned}\tag{S3}
	\end{equation}
	where
	\begin{align*}
		\mathbf{F} ^{\rm intra} _{i , j} (\mathbf{R}) 
		= \sum _{\mathbf{R} ^{\prime}} \sum _{\nu} \left[ H _{i , \nu} (\mathbf{R} ^{\prime}) \, \mathbf{r} _{\nu , j} (\mathbf{R} - \mathbf{R} ^{\prime}) - \mathbf{r} _{i , \nu} (\mathbf{R} - \mathbf{R}^{\prime}) \, H _{\nu , j} (\mathbf{R} ^{\prime}) \right]
	\end{align*}
	and 
	\begin{align*}
		\mathbf{F} ^{\rm inter} _{i , j} (\mathbf{R}) 
		= \mathbf{R} \, H _{i , j} (\mathbf{R}) .
	\end{align*}
	Here, \(\mathbf{r} _{i , j} (\mathbf{R}) = \langle W _{i , \mathbf{0}} | \mathbf{r} | W _{j , \mathbf{R}} \rangle\) is the element of the position matrix obtained from the Wannier90 package \cite{mostofi2008wannier90}.

\end{document}